# Benchmarking the Upright CT in the World’s First Clinical Ultra-Compact Upright Proton Therapy System

Zhuoran Jiang[1,^], Samuel Graham[2], Adam Johansson[1], Veng Jean Heng[1], Xianjin Dai[1], Susan M Hiniker[1], Yuan James Rao[1], Billy W Loo Jr[1], Lei Xing[1], Murat Surucu[1], Yong Yang[1], Cynthia Fu-Yu Chuang[1,*], Serdar Charyyev[1,*]

[1] Department of Radiation Oncology, Stanford University School of Medicine, Palo Alto, CA, USA
[2] Leo Cancer Care, Middleton, WI, USA
[*] Shared senior authorship
[^] Corresponding author (email: zhuoranj@stanford.edu)

# Abstract

**Purpose:** To characterize the imaging, mechanical, and proton-specific performance of Marie upright computed tomography (CT) integrated into a clinically operating ultra-compact upright proton therapy system.

**Methods:** Commissioning included volume CT dose index ($CTDI_{vol}$) measurements, mechanical testing of the scanner, six-degree-of-freedom platform, and chair, and isocenter alignment during chair rotation. Eight ACR phantom scans assessed longitudinal image quality. Catphan 504 scans evaluated scanner-tilt effects and compared upright CT with GE and Siemens supine CTs. The upright Hounsfield unit (HU)–to–stopping-power ratio (SPR) calibration, derived using a CIRS 062M phantom, was compared with both supine CT curves. CT-derived water-equivalent thickness (WET) was compared with 227-MeV proton range-shift measurements in ex-vivo heterogeneous tissues and homogeneous tissue-like phantoms.

**Results:** At 120kVp, upright $CTDI_{vol}$ was 21.45 mGy (head) and 10.54 mGy (abdomen). Mechanical performance met AAPM TG-66 criteria. Imaging-to-radiation isocenter displacements were 1.00 and 0.84 mm at 0° and 5° backrest angles, respectively. Across longitudinal ACR acquisitions, all image quality metrics passed the vendor-specified criteria except that contrast-to-noise ratio was slightly below 1.0 in two-out-of-eight scans, and polyethylene HU exceeded the acceptance limit in six of eight. Catphan evaluation showed a comparable image quality among Marie upright, Siemens, and GE CT except Marie upright CT showed a slightly worse low contrast resolution. With scanner tilting from 0° to 10°, >5%-deviations in HU values were observed for polystyrene and low-density polyethylene inserts in Catphan. Upright SPRs agreed with both supine CT curves within 5% over −750 to 2000 HU. Absolute WET differences were <3% for ex-vivo tissues and bone-like phantoms, and up-to-8.27% for lung-like phantoms.

**Conclusions:** These findings support non-thoracic proton simulation, planning, and image guidance with Marie upright CT. Low-contrast detectability and SPR through lung warrant further evaluation.

# 1. Introduction

Compared to photons, protons offer substantial advantages for radiation therapy due to their unique depth-dose characteristics. Their steep distal dose falloff can markedly reduce the dose to organs at risk beyond targets and enable dose escalation. Especially for pediatric patients, reducing radiation exposure to developing tissues can lower the risk of long-term complications and secondary cancers [1]. However, access to proton therapy remains constrained by the size, complexity, and cost of conventional facilities [2]. An ultra-compact upright configuration offers a potential alternative by combining a compact proton accelerator and fixed-beam delivery system with a rotating upright chair. This approach reduces the mechanical complexity and physical footprint of the treatment system and permits installation within an existing radiotherapy vault [3, 4]. The potential benefits of upright proton therapy extend beyond reductions in facility footprint and cost. Gravity- and posture-dependent anatomical changes may alter the positions and spatial relationships of targets and organs at risk in the thoracic, abdominal, and pelvic regions. For selected patients and disease sites, upright positioning may increase target-to–organ-at-risk separation, reduce anatomical overlap, expand the range of favorable beam orientations, or reduce the amount of heterogeneous anatomy traversed by the proton beam [5-9].

Realizing these potential benefits clinically requires simulation and treatment in a reproducible upright position, together with image guidance to verify patient positioning before beam delivery. Our institution recently installed and initiated patient treatment using the world’s first clinically operated ultra-compact upright proton therapy system [10, 11], which integrates the Mevion S250-FIT™ (Mevion Medical Sytems, Littleton, MA, USA) proton delivery system with the Leo Cancer Care (LCC) Marie™ (Leo Cancer Care, Middleton, WI, USA) upright imaging and positioning platform. Within this system, the LCC Marie platform enables both upright simulation and image guidance by combining an upright computed tomography (CT) scanner with a rotating six-degree-of-freedom (6-DOF) positioning platform and a chair with movable parts [12].

To establish its suitability for clinical proton therapy, the integrated upright imaging and positioning platform requires comprehensive commissioning. CT images provide both patient geometry and stopping power ratio (SPR) for dose calculations. Deficiencies in image quality or geometric accuracy can introduce systematic errors in treatment planning and dose calculations, thus compromising the efficacy of the treatment. Previous studies have established the initial technical feasibility of this LCC Marie upright CT system (here and after referred to as the Marie upright CT). Slagowski et al. characterized imaging dose, CT-number accuracy, uniformity, low- and high-contrast performance, geometric integrity, and scanner-specific CT-number-to-density and CT-number-to-SPR calibrations [4]. They also compared photon and proton dose calculations performed on upright CT images with calculations performed on registered recumbent CT images of an anthropomorphic phantom. More recently, Yan et al. evaluated longitudinal CT-number stability, phantom-size dependence, SPR calibration, and the feasibility of a simplified configuration for routine quality assurance [13]. However, previous studies have not fully addressed chair–scanner interface commissioning, comprehensive image quality assessment across scanner-tilt angles and benchmarking against state-of-the-art supine CT systems, or validation of Hounsfield units (HU)-to-SPR calibration using direct proton range measurements. The 6-DOF patient-positioning platform and chair determines patient position and orientation during simulation and image guidance, making commissioning of the chair–scanner interface essential to establish positioning accuracy and reproducibility. Evaluation across scanner tilt angles is particularly relevant to this upright system, in which scanner inclination is coordinated with the chair backrest to accommodate the intended treatment posture. Image quality must therefore be characterized over the clinically relevant tilt range. Comparison with state-of-the-art supine CT systems provides an established clinical reference for interpreting upright CT performance and identifying potential limitations. Furthermore, errors in HU-to-SPR calibration propagate to calculated proton ranges, with potential implications for target coverage and normal-tissue sparing. Validation using direct proton range measurements therefore provides a physical assessment of calibration accuracy and its impact on CT-based range predictions. These gaps motivate a comprehensive commissioning study that evaluates mechanical performance, image quality, and proton range accuracy within the integrated upright system.

In this study, we comprehensively evaluated the Marie upright CT after its integration into the world’s first clinically operated ultra-compact upright proton therapy system. Besides CT safety and image-quality commissioning, we assessed the mechanical accuracy and reproducibility of the integrated 6-DOF platform and chair as well as the alignment of imaging and proton radiation isocenters during chair rotation. We evaluated image quality over time, across clinically available scanner tilt angles, and in comparison with two clinical supine CT scanners. In addition, we compared the upright HU-to-SPR calibration with both supine CT calibrations and the Imaging and Radiation Oncology Core (IROC) reference. Proton range measurements with a Zebra multilayer ionization chamber (MLIC) (IBA Dosimetry GmbH, Schwarzenbruck, Bavaria, Germany) provided an independent measure of water-equivalent thickness (WET). We compared these measurements with calibration-derived SPR for ex-vivo heterogeneous tissues and homogeneous lung- and bone-like phantoms.

# 2. Methods

## 2.1 Upright CT Integrated with the Clinical Proton Therapy System

The Marie upright CT system was installed as the imaging and positioning component of the Mevion S250-FIT proton therapy system at our institution. The Marie platform comprises a 32-slice helical CT scanner and a rotating 6-DOF patient-positioning chair. The CT bore is supported by vertically translating scanner arms and can be tilted by up to 10°, with a 5° increment. During CT acquisition, the chair remains stationary while the scanner translates vertically around the patient. The chair is used for both upright CT simulation and treatment positioning, and treatment beam orientations are achieved by rotating the chair relative to the fixed proton beamline (Fig. 1).

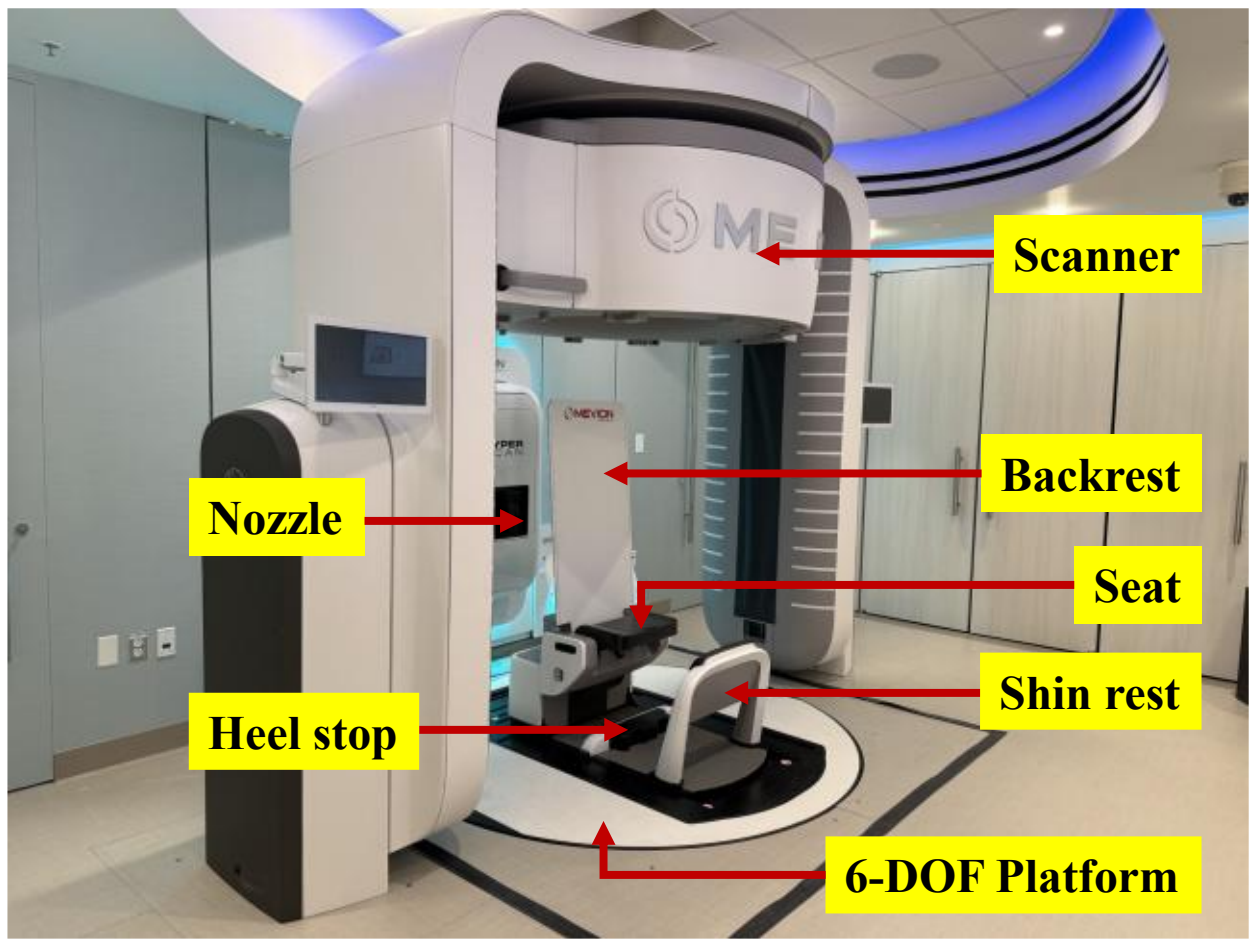

Fig. 1. LCC Marie upright CT integrated with the clinical proton therapy system.

CT protocols were established for quality assurance (QA) and clinical imaging. Protocols were set based on the current CT scanner limitations: single energy with120 kVp, Filtered Back Projection (FBP) reconstruction algorithm, Ramachandran–Lakshminarayanan (Ram-Lak) filter [14], and field-of-view (FOV) with 62 cm diameter for the clinical mode. Acquisition and reconstruction parameters are summarized in Table 1. Helical acquisition was used for all scans except CT dose measurements, which were performed in axial mode. Automatic exposure control (AEC) was set *OFF* for all protocols. Scanner tilt angle was set to 0° unless otherwise specified.

Table. 1. Imaging protocols.

| **Protocol Name** | **CTDI** | | **Image Quality QA** | | **SPR Calibration** | | **Clinical** |
| --- | --- | --- | --- | --- | --- | --- | --- |
| | Head | Abdomen | CatPhan | ACR | Head | Body | |
| Tube Voltage (kVp) | 120 | 120 | 120 | 120 | 120 | 120 | 120 |
| Tube Current (mA) | 225 | 225 | 250 | 250 | 250 | 250 | 250 |
| Rotation Time (s) | 1 | 1 | 1 | 1 | 1 | 1 | 1 |
| Pitch | 1 | 1 | 1 | 1 | 1 | 1 | 1 |
| Recon Algorithm | - | - | FBP | FBP | FBP | FBP | FBP |
| Recon Filter | - | - | RAM_LAK | RAM_LAK | RAM_LAK | RAM_LAK | RAM_LAK |
| Recon FOV (cm) | - | - | 62 | 25 | 28 | 50 | 62 |
| Pixel Size (mm) | - | - | 0.61 | 0.49 | 0.55 | 0.98 | 1.22 |
| Slice Thickness (mm) | - | - | 1 | 2 | 2 | 2 | 2 |

To benchmark this new scanner technology, performance of the Marie upright CT with 0° tilt was compared to another two state-of-the-art (SOTA) clinical CT simulators of GE OMNI Legend PET/CT (GE HealthCare, Waukesha, WI, USA) and Siemens Biograph mCT (Siemens Medical Solutions USA, Inc., Hoffman Estates, IL, USA).

## 2.2 Imaging and Mechanical Commissioning

### 2.2.1 CT Imaging Dose

CT imaging dose was evaluated in terms of volume CT dose index ($CTDI_{vol}$) using a standard 16-cm head and 32-cm body CTDI phantom and a 100-mm pencil ion chamber (model 10X6-3CT,

Radcal Corporation, Monrovia, CA, USA). Beam width ($N \times T$) at isocenter is 19.3 mm. The chamber was positioned at five locations at center, 12, 3, 6, and 9 o’clock, respectively, for three protocols including head and abdomen as shown in Table 1. Center and peripheral measurements were combined to obtain $CTDI_w$, which was divided by pitch to derive $CTDI_{vol}$. Each measurement was repeated three times.

### 2.2.2 Mechanical Performance and Isocenter Alignment

Mechanical tests were performed to verify the positional accuracy and reproducibility of all movable components throughout their clinically available ranges. At each nominal setting, independently measured positions and angles were compared with the corresponding indicator readings for the chair backrest angle, seat height, seat pan angle, heel-stop position, shin-rest position, platform translational position and rotational angle, CT tilt angle and vertical position, and laser position.

The isocentricity of the upright proton therapy system was evaluated using a Logos beam-measurement system (Logos Systems International, Scotts Valley, CA, USA). A ball-bearing target was aligned with the imaging isocenter, after which the chair was rotated to a series of angular positions and proton irradiation was performed at each position. Measurements were acquired with the backrest at 0° and 5°. Beam trajectories were reconstructed to estimate the isocenter, and the offset between target and isocenter was reported.

### 2.2.3 CT Image Quality

CT image quality was evaluated using two complementary phantom-based assessments. An ACR CT accreditation phantom (model 464, Sun Nuclear Corporation, Melbourne, FL, USA) was used for the primary quantitative characterization and longitudinal assessment of the Marie upright CT. Assessment using a Catphan 504 phantom (The Phantom Laboratory, Salem, NY, USA) was performed to evaluate scanner-tilt effects and to compare the upright CT with clinical supine CT simulators from GE (OMNI Legend PET/CT) and Siemens (Biograph mCT). Image acquisition and reconstruction parameters are shown in the *Image Quality QA* protocols in Table 1.

For the longitudinal assessment, eight ACR phantom scans were acquired using the Marie upright CT over a two-month period. Image analysis was performed using the Marie ACR image-quality reporting workflow, identified in the reports as ACR-1.5.0. Recorded endpoints included material-specific mean CT numbers, reconstructed slice thickness, spatial frequencies at 50%, 10%, and 1% modulation transfer function (MTF50, MTF10, and MTF1), contrast-to-noise ratio (CNR), geometric deviation, uniformity, noise, and ring-artifact magnitude. Geometric deviation was defined as the deviation of the measured fiducial separation from its nominal 100-mm value. Peripheral-to-central uniformity was defined as the largest absolute difference between the mean HU in a peripheral region of interest (ROI) and the central ROI.

To investigate potential image quality deviation across different CT scanner tilt angles, we scanned the Catphan 504 phantom on the Marie upright CT at 0° and 10° (the maximum clinically available tilt angle). For the inter-scanner comparison, we acquired the upright CT scan at 0° using the same phantom and compared it to the ones scanned on the GE Omni Legend PET/CT and the Siemens Biograph mCT. Image analysis was performed using SunCHECK Machine v6.0 (Sun Nuclear Corporation, Melbourne, FL, USA), in which the Catphan 504 analysis template was selected. Recorded endpoints included material-specific CT numbers, geometric distortion, MTF50, uniformity, normalized contrast, noise, slice thickness, and the minimum detectable diameter in the 1%-contrast target group.

## 2.3 HU-to-SPR Calibration and Verification

### 2.3.1 HU-to-SPR Calibration

A scanner-specific HU-to-SPR look-up table was generated for the LCC Marie upright CT using a CIRS 062M (Computerized Imaging Reference Systems, Inc., Norfolk, Virginia, USA) in accordance with the consensus procedure described by Peters et al. [15]. The phantom contained tissue-equivalent inserts spanning the range from lung-equivalent to high-density bone-equivalent materials and was scanned in the head and body configurations using the *SPR Calibration* protocols described in Table 1.

For each material insert, a cylindrical ROI was centered within the insert, with an in-plane diameter corresponding to 60% of the insert diameter and a longitudinal extent corresponding to 40% of the insert length. The mean HU within the ROI was recorded for each material. ROI placement was visually verified, and both in-plane and longitudinal HU profiles were reviewed to confirm CT-number stability before the measurements were used to generate the calibration. In accordance with the consensus framework, the phantom-insert data were combined with tabulated human-tissue data to improve the stability of the calibration. Scanner-specific CT numbers were estimated for the tabulated tissues, and their SPR values were calculated at a nominal proton energy of 100 MeV using the Bethe stopping-power formalism and the mean excitation energies specified in ICRU Report 49 [16]. The combined CT-number and SPR data were categorized into lung or low-density soft tissue, adipose tissue, soft tissue, and bone. Piecewise linear regressions were performed separately for the individual tissue groups. The tissue-specific regression segments were limited to their corresponding HU intervals and connected by straight-line segments to obtain a continuous and monotonically increasing HU-to-SPR curve. The final curve was implemented in RayStation (v2024A SP3, RaySearch Laboratories AB, Stockholm, Sweden) for proton dose and range calculations and was compared with the curves derived from two clinical supine CT simulators (GE OMNI Legend PET/CT and Siemens Biograph mCT) using the same protocols.

### 2.3.2 HU-to-SPR Verification

An independent verification of the HU-to-SPR calibration of the integrated Marie upright CT was performed through the Imaging and Radiation Oncology Core (IROC) Houston CT-number–relative linear stopping power (CT–RLSP) phantom audit. A polyethylene cuboid containing five reference materials and an air cavity was scanned using the standard 120 kVp protocol. IROC used scaled x-ray CT numbers and the known RLSP values of the phantom materials to derive a reference conversion curve. The institutional conversion curve implemented in RayStation 2024A was compared with the IROC-derived curve, and percentage differences in RLSP were evaluated against the IROC agreement criterion of ±15%. The institutional curve was additionally compared with the community mean and corresponding ±2 standard deviation bounds derived from more than 60 CT scanners at proton therapy centers monitored by IROC.

Besides IROC, we also used a Zebra MLIC to measure the water equivalent thickness (WET) of five types of ex-vivo animal tissues including fat, heart, liver, bone, and muscle in an experimental configuration. In addition to the animal tissue, we also measured SPRs using six homogeneous tissue-like cubic phantoms including four lung-like phantoms and two bone-like phantoms. During measurements, each tissue was positioned upstream of the MLIC. 227-MeV pencil beams were delivered through the tissue. The resulting integral depth-dose distribution was recorded with the MLIC. A reference measurement was acquired using the same beam and measurement geometry without tissues. The distal proton range, $R_{90}$, was defined as the depth on the distal falloff at which the measured integral depth-dose decreased to 90% of its maximum value. The tissue WET was calculated from the corresponding shift in $R_{90}$ relative to the reference measurement acquired without the tissue.

After the MLIC measurement, tissues were scanned and reconstructed using the Marie upright CT with the *Clinical* protocol described in Table 1, and were then imported into RayStation. For the heterogeneous tissue phantoms, radiopaque markers were placed after beam delivery to identify the entrance and exit points and the beam trajectory on the CT images. In the treatment planning system (TPS), plans were designed consisting of beams with the same nominal energy and path as that used in the experimental measurement. Proton dose and range calculations were performed using the commissioned scanner-specific upright CT HU-to-SPR curve. For the homogeneous tissue-like phantoms, mean HU were extracted from the CT images and SPRs were interpolated using the HU-to-SPR curve. WET was calculated by multiplying SPR and physical thickness. Agreement between the TPS-calculated and MLIC-measured WET values was quantified using the signed percentage difference for each tissue.

# 3. Results

## 3.1 CT Imaging Dose

At 120 kVp, the Marie upright CT yielded lower measured $CTDI_{vol}$ values than either supine scanner for the clinical head and abdomen protocols, as shown in Table 2.

Table. 2. Volume CT dose index ($CTDI_{vol}$) for each scanner and clinical protocol acquired at 120 kVp.

| Protocol | Scanner | Tube current-time product (mAs) | $CTDI_{vol}$ (mGy) |
| --- | --- | --- | --- |
| Head | Marie upright CT | 225 | 21.45 |
| | GE supine CT | 200 | 38.2 |
| | Siemens supine CT | 410 | 57.7 |
| Abdomen | Marie upright CT | 225 | 10.54 |
| | GE supine CT | 200 | 17.5 |
| | Siemens supine CT | 200 | 12.7 |

## 3.2 CT Mechanical Performance

Overall, the Marie upright CT mechanical performance (Table 3) meets the AAPM TG-66 criteria. Across the tested ranges, deviations were ≤0.9 mm for the chair seat height, heel-stop position, and shin-rest position. Angular deviations were ≤0.3° for the backrest and ≤1° for the seat pan. Platform translation deviations were ≤0.2 mm in the left–right direction and ≤0.5 mm in the superior–inferior direction, with no measurable deviation in the anterior–posterior direction. Pitch and roll deviations were 0.03° and 0.06°, respectively, both within the study-specific angular limits derived from the TG-66 tabletop orientation tolerance. The axial rotation deviation was 0.30° over the tested range of 0° to 270°, exceeding the vendor-specified accuracy of ±0.1°. The measured CT scanner tilt agreed with the indicated angle throughout the tested range of 0° to 10°. Scanner height and laser position were both within 1 mm of their nominal values.

Table. 3. Mechanical commissioning results for the Marie upright CT and integrated patient-positioning system.

| Tests | Tested Range | Reported Absolute Deviation | Vendor-specified Travel Range | Vendor-specified accuracy | TG66 criteria |
| --- | --- | --- | --- | --- | --- |
| Chair backrest angle | −15° to +15° | ≤0.3° | −15° to +15° | ±1° | N/A |
| Chair seat height | 37.51 to 84.97 cm | ≤0.7 mm | 34.7 to 55 cm | ±1 mm | ±1mm |
| Chair seat pan angle | 0° to 60° | ≤1° | 0° to 60° | ±1° | N/A |
| Chair heel-stop position | 2.12 to 41.66 cm | ≤0.9 mm | Not specified | ±1 mm | N/A |
| Chair shin-rest position | 10.05 to 50.00 cm | ≤0.3 mm | Not specified | ±1 mm | N/A |
| Platform left–right translation | −13.5 to +13.5 cm | ≤0.2 mm | ±15 cm | ±0.3 mm | ±1mm |
| Platform superior–inferior translation | −25 to +46 cm | ≤0.5 mm | 70 cm total | ±0.3 mm | ±1mm |
| Platform anterior–posterior translation | −20 to +15 cm | 0 mm | −35 to +20 cm | ±0.3 mm | ±1mm |
| Platform pitch | −3° to +3° | 0.03° | ±3° | ±0.5° | ±0.07° [+] |
| Platform roll | −3° to +3° | 0.06° | ±3° | ±0.5° | ±0.14° ^ |
| Platform axial rotation | 0° to 270° | 0.30° | Continuous 360° | ±0.1° | N/A |
| CT scanner tilt | 0° to 10° | 0° | 15° | ±0.5° | ±1° |
| CT scanner height | −61.8 to +83.8 cm | ≤1 mm | 160 cm total | ±0.3 mm | ±1 mm * |
| Laser positioning | N/A | ≤1 mm | Not specified | Not specified | ±2 mm |

+ Orientation of tabletop tolerance in TG66 (2mm over CT scanner height travel range 160cm)

^ Orientation of tabletop tolerance in TG66 (2mm over CT bore size 85cm)

* Table longitudinal motion tolerance in TG66

For the machine isocentricity, the offsets (X, Y, Z) between the imaging center and the radiation isocenter were (-0.55 mm, 0.83 mm, 0.04 mm) and (-0.61 mm, 0.34 mm, 0.46 mm), corresponding to three-dimensional displacements of 1.00 mm and 0.84 mm at backrest at 0° and 5°, respectively.

### 3.3 CT Image Quality

Longitudinal image-quality results evaluated using the ACR phantom are summarized in Table 4, and representative slices are shown in Fig. 2. Across the eight acquisitions, the inter-acquisition standard deviation of the material-specific mean CT numbers ranged from 0.5 to 1.9 HU. Bone, air, acrylic, and water values remained within their respective report-defined acceptance intervals in all acquisitions. Polyethylene values ranged from -83.0 to -79.7 HU, near the upper acceptance limit of -82 HU, and were flagged as out of tolerance in six acquisitions. All acquisitions satisfied the configured spatial resolution ($MTF_{50}$ and $MTF_1$), slice thickness, spatial integrity, image noise, image uniformity, and ring artifact magnitude criteria. CNR was 1.193 ± 0.264, with values below the configured threshold of 1.0 in two of the eight scans.

Table. 4. Longitudinal upright CT image-quality measurements using the ACR 464 phantom (eight acquisitions).

| Parameter | Mean±SD | Range | Vendor Specification | Passed Scan# |
| --- | --- | --- | --- | --- |
| Slice Thickness ramp 1 (mm) | 2.06 ± 0.18 | 2.0 – 2.5 | 1.5 – 2.5 | 8/8 |
| Slice Thickness ramp 2 (mm) | 2.00 ± 0.00 | 2.0 – 2.0 | 1.5 – 2.5 | 8/8 |
| MTF50 (lp/cm) | 4.41 ± 0.08 | 4.3 – 4.5 | ≥4.0 | 8/8 |
| MTF10 (lp/cm) | 8.06 ± 0.14 | 7.8 – 8.2 | Not specified | N/A |
| MTF1 (lp/cm) | 11.48 ± 0.16 | 11.2 – 11.7 | ≥10.0 | 8/8 |
| Geometric Distortion (mm) | 0.34 ± 0.07 | 0.21 – 0.47 | ≤1.0 | 8/8 |
| Uniformity (HU) | 5.48 ± 0.51 | 4.4 – 6.1 | ≤7.0 | 8/8 |
| Noise (HU) | 6.38 ± 0.11 | 6.25 – 6.56 | 5.3 – 7.1 | 8/8 |
| CNR | 1.19 ± 0.26 | 0.94 – 1.74 | ≥1.0 | 6/8 |
| Ring-artifact Magnitude (HU) | 3.28 ± 1.88 | 1.92 – 7.23 | ≤30 | 8/8 |

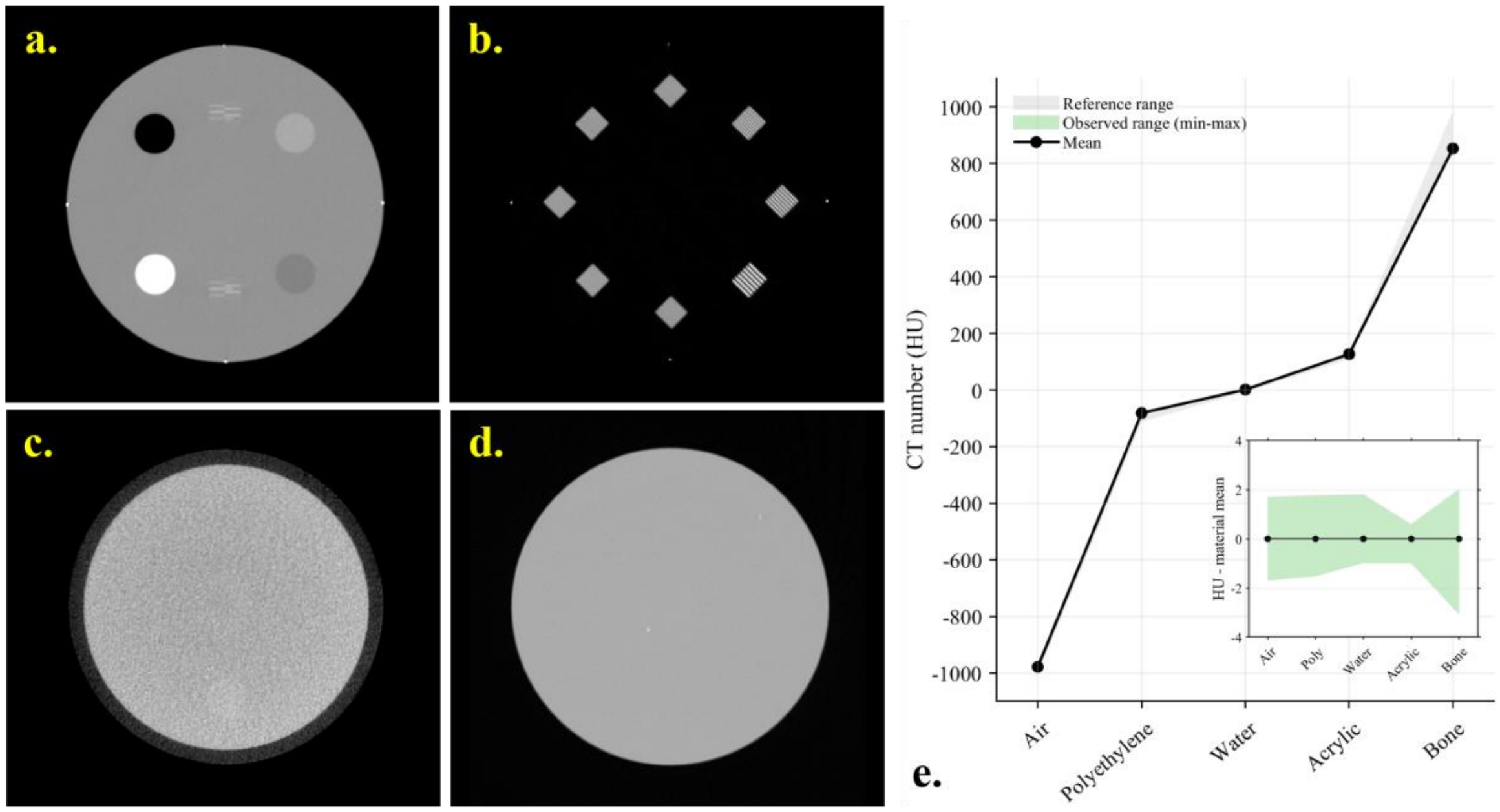

Figure 2. Representative Marie upright CT images of the ACR 464 phantom (250-mm reconstruction field of view, 120 kVp, 250 mAs, and 2-mm slice thickness). Panel (e) shows mean CT numbers for five materials across eight acquisitions between July and September 2026. The gray band denotes the report-defined reference intervals, and the green band denotes the observed minimum–maximum range. The inset displays the observed range after subtraction of each material’s mean.

Inter-scanner image quality comparison results evaluated using the CatPhan 504 phantom are summarized in Table 5, and representative slices are shown in Fig. 3. Material-specific CT numbers differed among the scanners, with the largest upright-to-supine differences occurring for the air and Teflon inserts. Overall, Marie upright CT shows comparable image quality to clinical supine CT simulators from GE and Siemens, while the low contrast resolution is inferior to that of the other two CTs.

Table. 5. Inter-scanner image quality comparison using a CatPhan 504 phantom.

| Parameter | Marie Upright CT | Siemens Supine CT | GE Supine CT |
| --- | --- | --- | --- |
| Geometric Distortion (mm) | 0.08 | 0.12 | 0.06 |
| MTF50 (lp/cm) | 4.0 | 3.4 | 5.1 |
| Uniformity (HU) | -2.98 | -1.22 | -4.94 |
| Normalized Contrast | 0.89 | 0.89 | 0.90 |
| Noise (HU) | 10.59 | 7.27 | 10.4 |
| Slice Thickness Deviation (mm) | 0.48 | 0.35 | 0.40 |
| Low contrast (mm) | 7 | 6 | 5 |

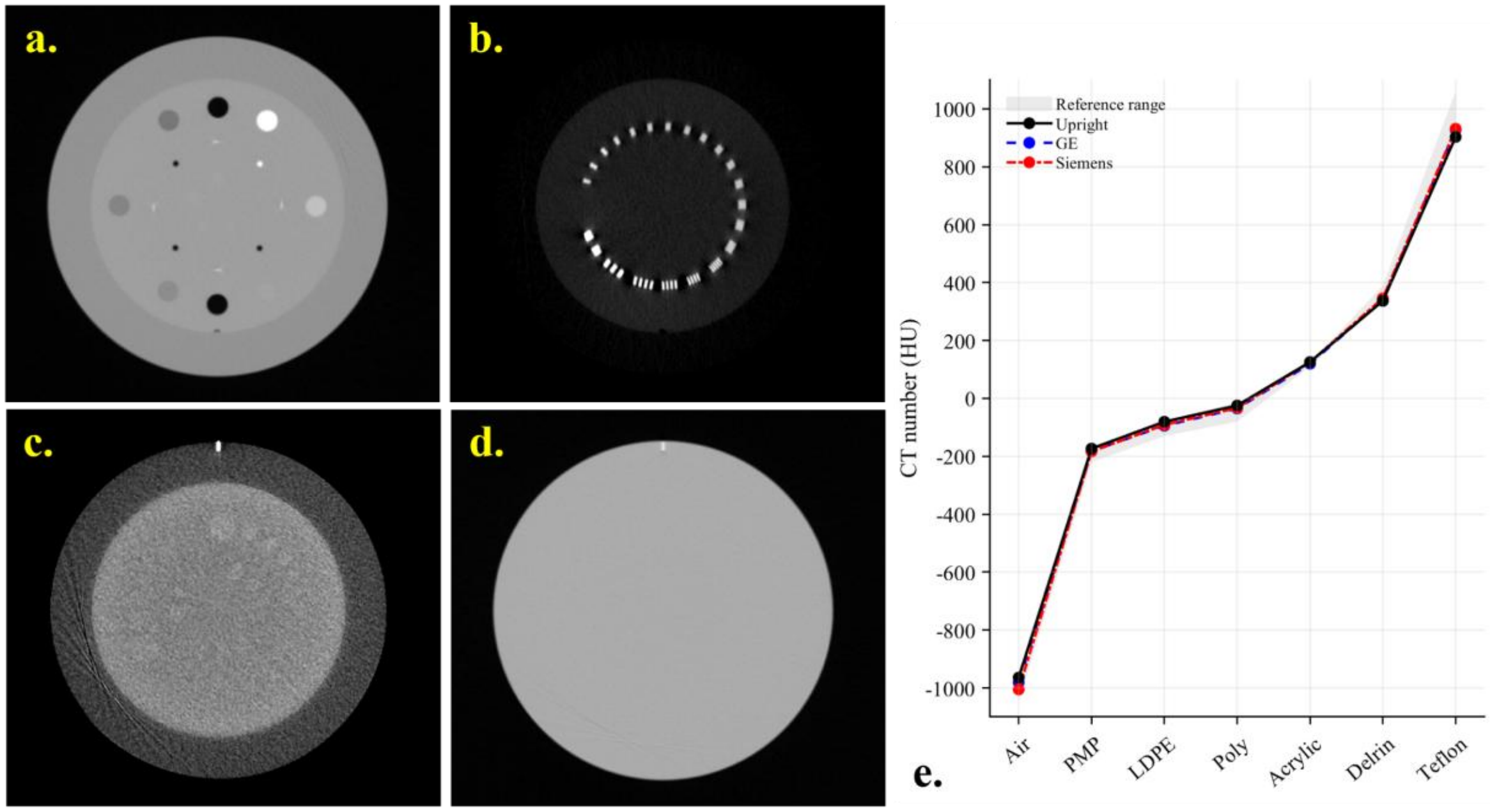

Fig. 3. Representative slices from Marie upright CT scan of CatPhan 504. (FOV: 620mm; 120kVp, 250mAs; Slice Thickness: 2mm). (e) shows the comparison of the HU values for the 7 materials in the phantom measured by Marie upright CT, GE OMNI Legend PET/CT, and Siemens Biograph mCT. The gray band denotes the specified material reference intervals.

Evaluation of Marie Upright CT scanner tilt on image quality using the CatPhan 504 phantom is shown in Table 6. Overall, Marie upright CT shows stable image quality across the available clinical tilt angles between 0° and 10°. However, we observed obvious (>6%) HU deviations for some non-air inserts including polystyrene and low-density polyethylene (LDPE).

Table. 6. Image quality evaluation with different tilt angles using a CatPhan 504 phantom.

| Parameter | | Angle 0° | Angle 10° |
| --- | --- | --- | --- |
| Geometric Distortion (mm) | | 0.08 | 0.07 |
| MTF50 (lp/cm) | | 3.6 | 3.7 |
| Uniformity (HU) | | -3.58 | -3.86 |
| Normalized Contrast | | 0.88 | 0.89 |
| Noise (HU) | | 12.85 | 12.2 |
| Slice Thickness Deviation (mm) | | 0.53 | 0.45 |
| Low contrast (mm) | | 8 | 5 |
| HU | Air | -962.08 | -955.99 |
| | Teflon | 911.68 | 913.94 |
| | Delrin | 344.08 | 337.76 |
| | Acrylic | 129.36 | 127.79 |
| | Polystyrene | -24.27 | -19.15 |
| | LDPE | -79.75 | -74.25 |
| | PMP | -167.24 | -166.80 |

LDPE: Low density polyethylene; PMP: Polymethylpentene.

## 3.4 HU-to-SPR Calibration and Verification

The scanner-specific HU-to-SPR calibration curves for the Marie upright CT, GE OMNI Legend PET/CT, and Siemens Biograph mCT are shown in Fig. 4. At matched HU values, SPRs assigned by the upright CT differed by less than 5% from both supine CTs over −750 to 2000 HU. At −750 HU, SPR derived from the upright CT was 4.94% and 2.11% lower than those of GE and Siemens, respectively, representing the maximum absolute relative differences over this HU range. Agreement was particularly close between −150 and 150 HU, with maximum absolute relative differences of 0.64% and 0.25% relative to GE and Siemens, respectively. In the bone region, the upright CT curve lay between the two supine curves; at 2000 HU, its SPR was 1.9526, compared with 1.9315 for GE and 1.9682 for Siemens, corresponding to differences of +1.09% and −0.79%, respectively.

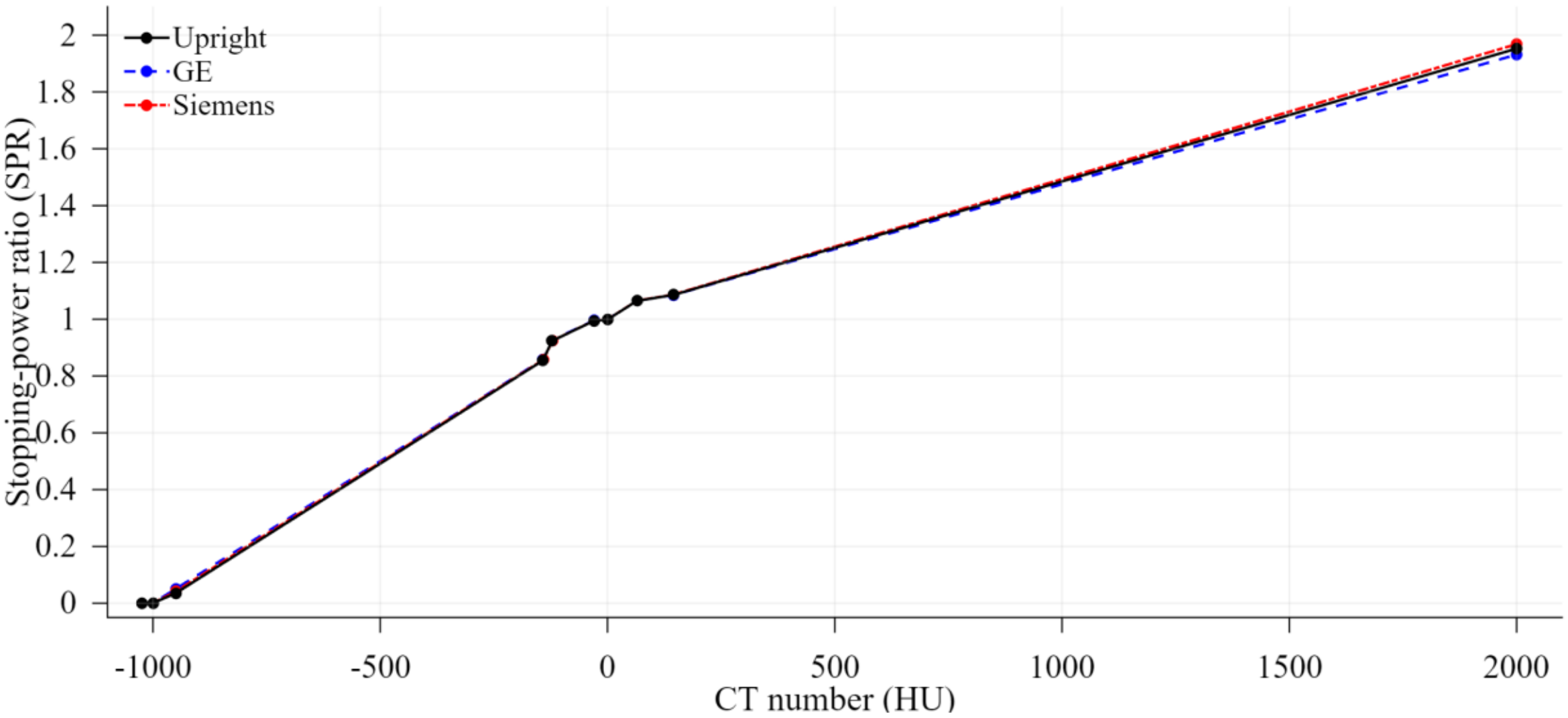

Fig. 4. HU-to-SPR curves derived from Marie upright CT, GE OMNI Legend PET/CT, and Siemens Biograph mCT, respectively.

IROC assessment of the 120 kVp protocol showed that absolute differences between the institutional HU-to-SPR conversion curve and the phantom-derived reference were within 5% at sampled scaled CT numbers near that of water and above. Larger discrepancies occurred below the water reference, including an approximately 8% deviation at an intermediate scaled CT number and a maximum deviation of 16% at low scaled CT numbers, as shown in Fig. 5. The maximum deviation in the low-HU region slightly exceeded IROC’s ±15% agreement criterion. In the community comparison, the institutional curve was within the reference mean ±2 standard deviations at all sampled points except those at very low scaled CT numbers.

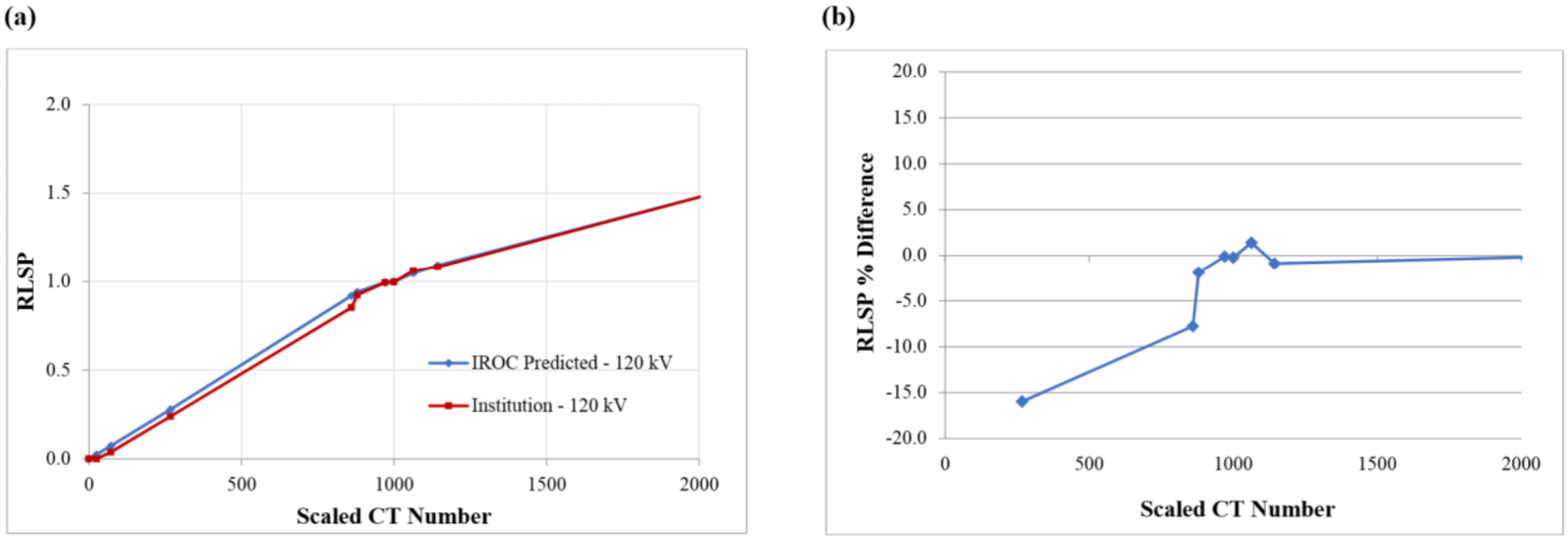

Fig. 5. IROC assessment of the Marie upright CT HU-to-SPR calibration at 120 kVp. (a) Institutional (our) and IROC phantom-derived conversion curves; (b) percentage differences in relative linear stopping power (RLSP). Scaled CT numbers of 0 and 1000 denote air and water, respectively.

For the ex-vivo verification, the Marie upright CT calibration was configured in RayStation for proton dose and range calculations. The differences between the TPS-calculated and experimentally measured WET values were 1.19%, -1.13%, -2.19%, -0.92%, and 1.44% for fat, heart, liver, muscle, and bone, respectively. The extracted HU values for the homogeneous lung-like phantoms were -732HU, -788HU, -744HU, and -670HU, corresponding to WET differences of 1.24%, 3.20%, 8.27%, and 0.28%, respectively; the extracted HU for the homogeneous bone-like phantoms were 1273HU and 1276HU, corresponding to WET differences of 2.85% and 2.76%, respectively. A positive difference percentage indicates that the TPS-derived SPR is lower than that from measurement.

## 4. Discussions

This study presents the commissioning and proton-specific validation of the Marie upright CT after its integration into the world’s first clinically operating ultra-compact upright proton therapy system. Previous studies established the initial technical feasibility of the same upright CT scanner and characterized its longitudinal CT-number stability [4, 13]. The present work extends these investigations from stand-alone scanner characterization to evaluation of the complete clinical imaging and positioning configuration. In addition to conventional CT-dose and image quality testing, we evaluated the mechanical performance of the integrated 6-DOF platform and chair positioning system. We also performed measurement-based validation of the scanner-specific HU-to-SPR calibration using direct proton range measurements through five types of ex-vivo animal tissues. Together, these complementary assessments provide evidence supporting the clinical implementation of upright CT for proton therapy.

The $CTDI_{vol}$ values measured for the head and abdomen protocols were comparable to those of our clinical supine CT simulators from GE and Siemens. The longitudinal ACR assessment demonstrated limited variation in material-specific mean CT numbers, high-contrast spatial resolution, and noise over the observation period. The Catphan comparison provides a complementary benchmark against two clinical supine CT simulators from GE and Siemens. The Marie upright CT showed an overall comparable image quality compared to the other two CTs. Low-contrast performance emerged as an area for improvement in both assessments. The ACR CNR fell below the configured threshold in two acquisitions, while the upright CT had a larger minimum detectable CatPhan 1%-contrast target diameter than the other two clinical supine CTs. Slagowski et al. also reported a median CNR below the specified threshold for the same scanner design [4]. These findings motivate further optimization of acquisition and reconstruction for low-contrast imaging tasks. In addition, we observed substantial (>6%) HU deviations for some non-air inserts between different scanner tilt angles, which requires further longitudinal and cross-institutional assessments.

Nonuniformity and ring artifacts were observed in phantom and patient scans, with representative examples provided in the Supplementary Material. Instability in CT detector calibration was suspected to contribute to these artifacts, particularly the ring artifacts. Their clinical management depends on the intended imaging task, as simulation CT supports anatomical delineation and treatment planning, whereas localization imaging supports patient positioning. In our clinical workflow, conspicuous ring artifacts on simulation images prompt evaluation and troubleshooting with assistance from an on-site service engineer. For localization scans, images continue to be used when the artifacts are judged not to interfere with patient localization. These observations emphasize the importance of detector-calibration stability and assessment of image acceptability according to the intended clinical use.

Mechanical commissioning of the 6-DOF platform and chair system represents an important extension beyond previous technical assessments of the Marie upright CT [4, 13]. In a conventional CT simulator, the patient couch is an integral component of the simulation system. Therefore, the accuracy of its position indicators, motion, and geometric relationship with the scanner coordinate system must be verified during commissioning. The upright chair system serves an analogous function while incorporating additional articulated components that define patient posture and orientation during CT simulation and treatment positioning. The observed agreement between the indicated and independently measured positions supports the ability of the integrated chair platform to maintain the intended patient geometry throughout the simulation-to-treatment workflow. This is particularly important in a fixed-beam system, in which treatment orientations are achieved by rotating the patient rather than the gantry; consequently, errors in the chair platform could directly alter the planned geometry. The verified consistency between the chair orientation and CT scanner tilt further supports geometric correspondence between tilted image acquisition and the intended treatment position. Collectively, these findings demonstrate that the mechanical performance of the integrated imaging and positioning platform met the predefined commissioning criteria over the evaluated operating ranges. They also establish a quantitative baseline for routine quality assurance and longitudinal performance monitoring.

The machine isocentricity measured using Logos complemented the mechanical assessments by evaluating the geometric relationship between imaging center and proton beam delivery center during chair rotation. This verification is particularly relevant to fixed-beam upright proton therapy, in which the chair establishes treatment orientations while maintaining target alignment with the proton beam. The three-dimensional displacements were 1.00 mm and 0.84 mm at backrest at 0° and 5°, respectively, demonstrating close imaging-to-radiation isocenter agreement in both backrest configurations.

The scanner-specific HU-to-SPR calibration derived using the Marie upright CT agrees well with the clinical calibration curves derived from the Siemens and GE supine CT simulators, with absolute relative SPR differences below 0.65% over −150 to 150 HU and below 1.1% over 150 to 2000 HU. Agreement within 5% was maintained down to −750 HU. These findings provide evidence that the upright scanner produces an HU-to-SPR relationship within the range of established clinical systems. Nevertheless, agreement among calibration curves does not independently establish the accuracy of proton range prediction. Measurement-based ex-vivo animal tissue experiment provides a more direct proton-specific evaluation. In this study, we compared the WET values calculated by TPS and those measured by MLIC for five kinds of ex-vivo animal tissues. All discrepancies were within 2.2%, which were below the 3.5% uncertainty used for robust proton treatment planning at our institution. Noted that it validates the path-integrated WET, rather than directly measuring the independent SPR of each tissue. The measured discrepancy incorporates the combined effects of CT acquisition and reconstruction, HU-to-SPR conversion, proton beam delivery, MLIC range determination, and retrospective beam path localization. Consequently, the experiment provides an end-to-end assessment of the Marie upright CT-based proton range-calculation chain instead of identifying the contribution of individual component to the observed difference. Complementary measurements in homogeneous phantoms evaluated WET calculated as the interpolated SPR multiplied by the physical phantom thickness. The two bone-like phantoms, with mean CT numbers of 1273 and 1276 HU, showed WET discrepancies of 2.85% and 2.76%, respectively, providing additional support for the calibration in the high-density region. However, greater variability was observed in the low-density region. The IROC assessment identified a maximum deviation of 16% at low scaled CT numbers, slightly exceeding its ±15% agreement criterion, while differences near water and above remained within 5%. This finding is compatible with the inter-scanner results because the comparisons use different references. The homogeneous lung-like phantom measurements further characterized this region: among four phantoms spanning −788 to −670 HU, three showed WET discrepancies of 0.28%–3.20%, whereas the phantom at −744 HU showed a discrepancy of 8.27%. The TPS-derived SPRs were consistently lower than the measured ones for these lung-like phantoms.

The ex-vivo tissue and bone-like phantom measurements support continued use of the Marie upright CT calibration for non-thoracic proton treatment planning. These results provide supporting evidence for retaining our institution’s existing 3.5% uncertainty setting for non-lung tissues. However, the IROC findings and variable agreement among lung-like phantoms indicate a remaining limitation in the low-density region. Further investigation and validation using representative heterogeneous phantoms or tissue configurations are warranted. These evaluations should precede clinical application to thoracic treatments or other plans involving substantial traversal of low-density tissues.

Several limitations of the current clinical implementation of the Marie upright CT should be acknowledged. First, our clinical workflow is currently restricted to a 120-kVp tube voltage, a 62-cm-diameter FOV, a single RAM_LAK filter, and FBP reconstruction algorithm. Dual-energy acquisition and metal artifact reduction (MAR) were also unavailable in our clinical workflow, limiting material characterization and artifact suppression near metallic implants. Second, we observed intermittent instability during detector calibration, accompanied by artifacts in the reconstructed images. In simulation scans, these artifacts could bias local CT numbers and thereby alter the SPR values used for proton range calculations. Third, the absence of respiratory-correlated 4DCT further restricted upright simulation to targets with limited respiratory motion. Given the current x-ray tube’s limited heat capacity, its cooling performance should be evaluated under the thermal load expected during 4DCT acquisition. Fourth, Mechanical limitations included a clinically available scanner tilt range of approximately ±10°, compared with the nominal range of ±15°. Larger tilt angles require more mechanical clearance which can be challenging in clinical practice. And image quality deviation was observed between different tilt angles, making this specific feature less likely to be used routinely. The scanner drive belt required replacement on three occasions at our institution, underscoring the importance of monitoring positioning accuracy and verifying geometric calibration after servicing. Vertical gantry travel also requires adequate clearance between the scanner, chair, and patient throughout the scan. Finally, the proximity of the CT system to the treatment isocenter raises concerns about the exposure of its electronics to stray radiation during proton delivery. The reconstruction computer required replacement on three occasions at our institution. Secondary neutron exposure during proton delivery may have contributed to these failures, warranting evaluation of the neutron field at the computer’s location and its shielding adequacy. These limitations highlight opportunities to expand the system’s reconstruction and motion-resolved imaging capabilities, improve detector calibration stability, and strengthen the long-term reliability of its mechanical and electronic components.

Future work should include longitudinal monitoring of the image quality, mechanical performance, and machine isocentricity under routine clinical operating conditions to characterize long-term stability and identify potential performance drift. The ex-vivo WET validation is warranted to be extended to lung and heterogeneous beam paths that traverse lung, soft tissue, and bone. Such measurements would establish how the low-density discrepancies observed here affect range prediction along a thoracic beam path. In addition, the implementation and commissioning of advanced reconstruction capabilities, including MAR and alternative reconstruction filters, as well as motion-resolved CT imaging may further improve image quality and extend the applicability of the integrated upright platform to a wider range of clinical treatment scenarios.

In summary, this study extends the evaluation of the Marie upright CT from stand-alone scanner characterization to commissioning within an integrated clinical proton therapy platform. Comparisons with two clinical supine CT scanners provided benchmarks for image quality and HU-to-SPR calibration. Mechanical tests demonstrated satisfied positioning accuracy and imaging-to-radiation isocenter agreement. Direct proton range measurements showed that CT-derived WET agreed with measured WET within 2.19% for ex-vivo tissues and 2.85% for bone-like phantoms. These findings support continued use of the commissioned calibration with the institutional 3.5% range-uncertainty setting for the non-thoracic applications evaluated. The 8.27% WET discrepancy in one lung-like phantom and the 16% deviation from the IROC reference in the low-density region warrant further validation before extending clinical use to beam paths that traverse substantial lung tissues.

# Supplements

Figure S1 illustrates two artifact patterns observed on the Marie upright CT. The Advanced Electron Density Phantom (Sun Nuclear Corporation, Middleton, WI, USA) showed image nonuniformity near the lateral margins of an otherwise uniform region (Fig. S1a). Ring artifacts were occasionally observed on patient scans (Fig. S1b and S1c). Intermittent instability in detector air calibration was a suspected contributor. At our institution, localization scans with visible ring artifacts were used for image guidance only when the anatomy required for target localization remained clearly identifiable. When artifacts were observed on a simulation scan or interfered with target localization on an image guidance scan, on-site engineers investigated the issue and imaging was repeated until the artifacts resolved.

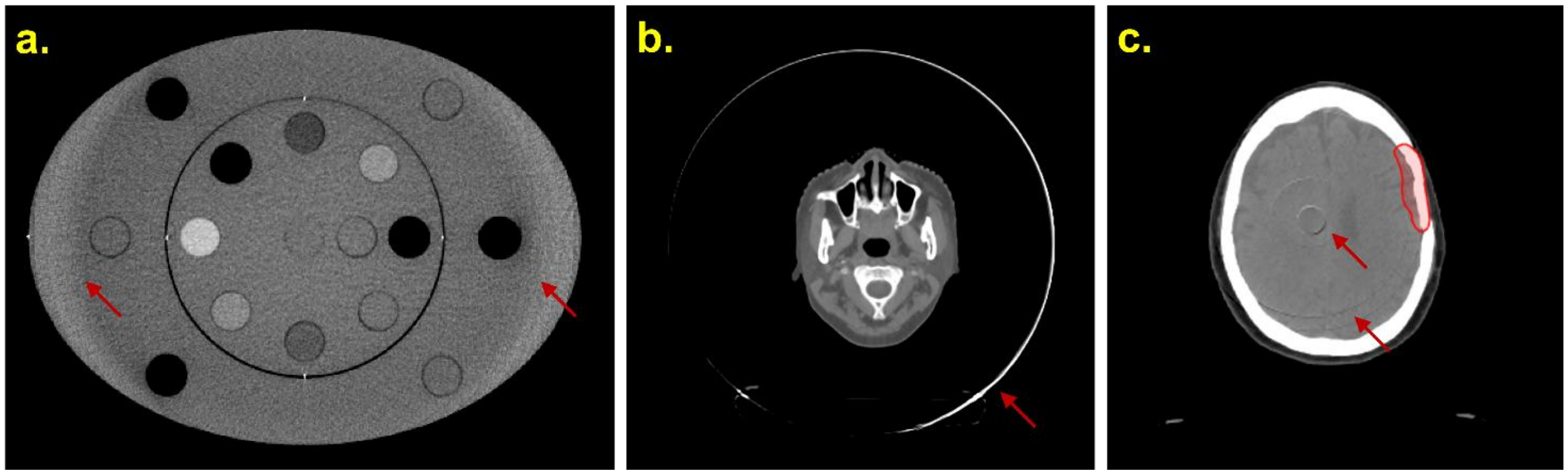

Figure S1. Representative artifacts in axial images acquired with the Marie upright CT. (a) Peripheral image nonuniformity in a large phantom (Advanced Electron Density Phantom, Sun Nuclear Corporation, Middleton, Wisconsin, USA). (b, c) Ring artifacts on patient localization scans. Red arrows indicate the artifacts in each panel. The red contour in (c) delineates the planning target volume (PTV).